\documentclass[%
 reprint,
 superscriptaddress,
 amsmath,amssymb,
 aps,
 showkeys,
 prx,
]{revtex4-2}

\usepackage{graphicx}%
\usepackage{multirow}%
\usepackage{amsmath,amssymb,amsfonts}%
\usepackage{amsthm}%
\usepackage{mathrsfs}%
\usepackage[title]{appendix}%
\usepackage{xcolor}%
\usepackage{textcomp}%
\usepackage{booktabs}%
\usepackage{algorithm}%
\usepackage{algorithmicx}%
\usepackage{algpseudocode}%
\usepackage{listings}%
\usepackage[colorlinks=true,
            linkcolor=blue,
            urlcolor=blue,
            citecolor=blue]{hyperref}
            
\usepackage{bm}
\usepackage{bbm}
\usepackage{upgreek}
\usepackage[normalem]{ulem}
\usepackage[patch=none]{microtype}

\renewcommand{\selectlanguage}[1]{}

\begin{document}
\title{Path-space inverse design over rugged landscapes via differentiable path reweighting}

\author{Maximilian M. Lechner}
\affiliation{%
 Institute of Science and Technology Austria (ISTA), Am Campus 1, 3400 Klosterneuburg, Austria
}%
\author{Peter G. Bolhuis}
\affiliation{van 't Hoff Institute for Molecular Sciences (HIMS)
University of Amsterdam, Amsterdam, The Netherlands
}%
\author{Carl P. Goodrich}
\email{carl.goodrich@ista.ac.at}
\affiliation{%
 Institute of Science and Technology Austria (ISTA), Am Campus 1, 3400 Klosterneuburg, Austria
}%

\begin{abstract}
Designing how a system evolves, rather than which states are stable, requires gradients of kinetic observables such as transition rates, first-passage times, and branching probabilities with respect to the underlying interactions. These observables are properties of trajectory ensembles and are often non-differentiable functions of individual trajectories, in which case differentiating through the simulation returns no useful gradient. Here, we combine path reweighting with automatic differentiation: rather than differentiating the trajectories, we differentiate the statistical weight assigned to each trajectory, which applies to any differentiable parameterization of the dynamics. In a rugged 40-parameter landscape, this approach steers trajectories into a chosen target well with over 98\% probability, or splits them among several wells in prescribed proportions, for passive and active particles, nonreciprocal dimers, and trimers with three-body interactions. Combined with transition interface sampling, it raises a rare-event rate by three orders of magnitude through a neural-network potential while reusing each trajectory ensemble across several optimization steps. These results establish a general route toward path-space inverse design.
\end{abstract}

\maketitle

The ability to control interactions between nanoscale components has created increasingly powerful opportunities for inverse design. Much of this effort has focused on static or structural targets, such as assembling a prescribed structure or stabilizing a desired phase~\cite{ke_three-dimensional_2012, wei_complex_2012, jones_programmable_2015, rogers_using_2016, hueckel_total_2021, zeravcic_colloquium_living, torquato_inverse_2009, dijkstra_predictive_2021, hubl_accessing_2025, hubl_polyhedral_2026}. However, many functions of molecular and nanoscale systems depend not only on which states are stable, but also on the underlying dynamics. Whether a designed structure forms at all is frequently decided by kinetics rather than by thermodynamic stability, as in DNA brick assembly~\cite{reinhardt_numerical_2014, jacobs_rational_2015} or colloidal assembly~\cite{osat_escaping_2024, Whitelam_learning_to_grow, Bupathy2022}. 
Unlike structural observables, kinetic quantities such as transition rates, first-passage times, and reaction outcomes are properties of ensembles of stochastic trajectories, and their systematic optimization is substantially more challenging.

Recently, one of us~\cite{bolhuis_optimizing_2023,Bolhuis2025} showed that path or Girsanov reweighting~\cite{girsanov_transforming_1960,kieninger_path_2021,kieninger_girsanov_2023} can be used to calculate how transition rates respond to changes in the underlying interaction potential and thereby optimize molecular models subject to kinetic constraints. This approach, however, relied on analytically derived sensitivities for linear perturbations of the form $V(\theta)=V_0+\theta\Delta V$,  where $\theta$ denotes a parameter governing the  perturbation $\Delta V$ to a reference potential $V_0$. Related path-weight (likelihood-ratio) gradients have also been used to variationally optimize nonequilibrium control forces and to design colloidal assembly far from equilibrium~\cite{das_variational_2021,singh_variational_2025}. For more general nonlinear perturbations the required bookkeeping for these analytic sensitivities becomes increasingly tedious as the dimensionality and complexity of the design space grow. This limitation becomes especially important for rugged dynamical landscapes, where many metastable states, saddle points, and competing pathways can collectively determine the observed kinetics. In such systems there need not be a single barrier, reaction coordinate, or microscopic parameter that provides an obvious handle for optimization. A general approach to kinetic inverse design therefore requires a way to calculate how trajectory-level observables respond to an arbitrary vector of parameters $\boldsymbol{\theta}$ defining the underlying dynamics.

One natural route to such gradients is to differentiate through the simulation itself, backpropagating through the integrator. For a fixed realization of the noise, this derivative is well defined, and it has been used to design assembly kinetics and nonequilibrium protocols~\cite{goodrich_designing_2021, sipka_differentiable_2023, engel_optimal_2023, wang_learning_2023, greener_differentiable_2024}. However, gradients accumulated over long trajectories can grow uncontrollably in chaotic or strongly stochastic dynamics~\cite{metz_gradients_2022}. More fundamentally, many kinetic observables are not smooth functions of the trajectory. Consider, for example, an attempt to control which of several terminal states a trajectory reaches first. The probability of reaching state $i$ can be estimated by classifying each trajectory according to the final state, but this discrete classification makes the gradient strictly zero when calculated through direct backpropagation. This is true even when the actual probability varies smoothly.

Here, we develop a framework that combines (Girsanov) path reweighting with automatic differentiation to overcome these difficulties. For an ensemble of stochastic trajectories, path reweighting quantifies how the statistical weight of each trajectory changes when the model parameters are varied. Automatic differentiation then provides the gradient of these path weights with respect to an arbitrary differentiable parameterization, $V(\bm{\theta})$. By pushing the parameter dependence into the weights this approach naturally handles non-differentiable observables. We first control stochastic outcomes in a rugged 40-parameter landscape for passive, three-body, active, and nonreciprocal systems. We then combine our framework with transition interface sampling (TIS) to optimize rare transition rates, including for highly parameterized machine-learned potentials, and show that trajectories can be reused to extrapolate gradients to new parameter values through finite path reweighting. Together, these results establish a general framework for path-space inverse design.

We focus on systems evolving according to  overdamped Langevin dynamics, for which stochastic forcing assigns a nontrivial probability density to every possible trajectory. Denoting the state of the system at step $k$ by $x_k$, the state at step $k+1$ is determined by a force $F(x_k;\boldsymbol \theta)$, controlled by model parameters $\boldsymbol \theta$, and white noise $\xi_k$, so that
\begin{equation}
    x_{k+1} - x_k = \frac{\Delta t}{\gamma}F(x_k;\boldsymbol \theta) + \left( \frac{2 k_B T \Delta t}{\gamma}\right)^{1/2} \xi_k,
\label{eq:SDE-1}
\end{equation}
where $\gamma$ is the friction coefficient, $k_BT$ is the thermal energy scale, and $\Delta t$ is the time step. For passive systems, $F(x_k;\boldsymbol \theta) = -\nabla V(x_k;\boldsymbol \theta)$.
Since the elements of $\xi_k$ are uncorrelated Gaussian random variables with zero mean and unit variance, we can calculate the probability density for any $x_{k+1}$ given $x_k$ and $\boldsymbol \theta$, which we can combine to form $\mathcal{P}[X;\boldsymbol \theta]$, the probability density of a trajectory ${X} = \left\{x_0, x_1,... \right\}$.
The probability of observing the same trajectory under a different parameter set $\boldsymbol \phi$ is related to the original trajectory probability through a path weight, defined as the ratio of the two path probabilities 
\begin{equation}
    W({X};\boldsymbol{\phi},\boldsymbol{\theta})
=
\frac{\mathcal{P}[{X};\boldsymbol{\phi}]}
{\mathcal{P}[{X};\boldsymbol{\theta}]}.
\label{eq:path_weight}
\end{equation}
Expressions for these path-probability ratios are well established for stochastic dynamics~\cite{girsanov_transforming_1960,kieninger_path_2021,kieninger_girsanov_2023}, and we refer to these works for further details. 

Suppose an ensemble of trajectories $\left\{X_i \right\}$ is generated using parameters $\boldsymbol \theta$, and $O[X, \boldsymbol \theta]$ is any observable defined on a single trajectory that could have explicit $\boldsymbol \theta$-dependence beyond the trajectory. 
The expectation value  $\langle O\rangle_\phi$ at nearby parameters $\boldsymbol \phi$ can be estimated without generating a new ensemble by weighting each trajectory according to how much more or less likely it would have been under the modified dynamics:

\begin{gather}
    \langle O\rangle_{\boldsymbol{\phi}}
= \sum_i \tilde{W}({X}_i;\boldsymbol{\phi},\boldsymbol{\theta})\,
O[{X}_i, \boldsymbol \phi]\\ 
\quad \tilde{W}({X}_i;\boldsymbol{\phi},\boldsymbol{\theta}) = \frac{
W({X}_i;\boldsymbol{\phi},\boldsymbol{\theta})
}{
\sum_j W({X}_j;\boldsymbol{\phi},\boldsymbol{\theta})
}
\end{gather}
This is the usual path-reweighting construction~\cite{kieninger_path_2021,bolhuis_optimizing_2023}. Importantly, $O$ can be essentially any quantity extracted from the trajectory ensemble, including a transition rate, first-passage time, or the probability of reaching a particular target state, and the observable itself need not be differentiable with respect to the microscopic model parameters.

Our key step is to treat this reweighted ensemble average as a differentiable function of $\boldsymbol \phi$. Once a trajectory has been generated, its path weight is simply a deterministic function of the stored trajectory and the model parameters. Automatic differentiation can therefore evaluate the gradient of the reweighted observable with respect to all components of $\boldsymbol \phi$

\begin{align}
    \nabla_{\boldsymbol{\phi}}
\langle O\rangle_{\boldsymbol{\phi}}
=
&\sum_i \tilde{W}({X}_i;\boldsymbol{\phi},\boldsymbol{\theta})\,
\nabla_{\boldsymbol{\phi}} O[{X}_i, \boldsymbol \phi]\nonumber \\
+ &\sum_i \left(\nabla_{\boldsymbol{\phi}} \tilde{W}({X}_i;\boldsymbol{\phi},\boldsymbol{\theta}) \right) O[{X}_i, \boldsymbol \phi]\,
\label{eq:reweighting_grad}
\end{align}
without differentiating through the stochastic generation of the trajectory itself \cite{griewank_evaluating_2008}. For the important 
case where no reweighting is done at all, $\boldsymbol\phi = \boldsymbol\theta$, 
Eq.~\ref{eq:reweighting_grad} simplifies to the well-known score
function (likelihood-ratio) estimator, known in machine learning as the REINFORCE 
algorithm~\cite{williams_simple_1992} and in stochastic dynamics for parameters only entering the drift as Malliavin weight sampling~\cite{warren_malliavin_2012}, 
see Appendix~\ref{sec:SI-score}. An analogous strategy has been used for static observables, where differentiating Boltzmann reweighting factors avoids backpropagation through molecular dynamics when training neural-network potentials~\cite{thaler_learning_2021,fuchs2025chemtrain}.
Here we lift this idea to path space, which makes kinetic and other trajectory-level
observables accessible. 
The complexity of the underlying model then becomes largely irrelevant: 
the same procedure applies whether $\boldsymbol \phi$ contains a 
single interaction parameter, dozens of parameters defining a rugged 
potential, parameters controlling many-body or nonequilibrium forces, or the weights of a machine-learned interaction model. In what follows, we assume that the observable does not explicitly depend on the parameters so that the first term in Eq.~\eqref{eq:reweighting_grad} vanishes. Including this term is a straightforward application of automatic differentiation.

In general our strategy is to define a loss function of the form $\mathcal{L} =(\left<O\right>_{\boldsymbol{\phi}} - O^{\mathrm{target}})^2$. We then use our differentiable path reweighting to calculate $\nabla_{\boldsymbol{\phi}} \mathcal{L}$ from $\nabla_{\boldsymbol{\phi}} \left<O\right>_{\boldsymbol{\phi}}$, which we feed into standard gradient-based optimizers (in our case, Adam~\cite{kingma_adam_2017}) to iteratively minimize $\mathcal{L}$.

\begin{figure}[!htbp]
    \centering
    \includegraphics[width=0.9 \linewidth]{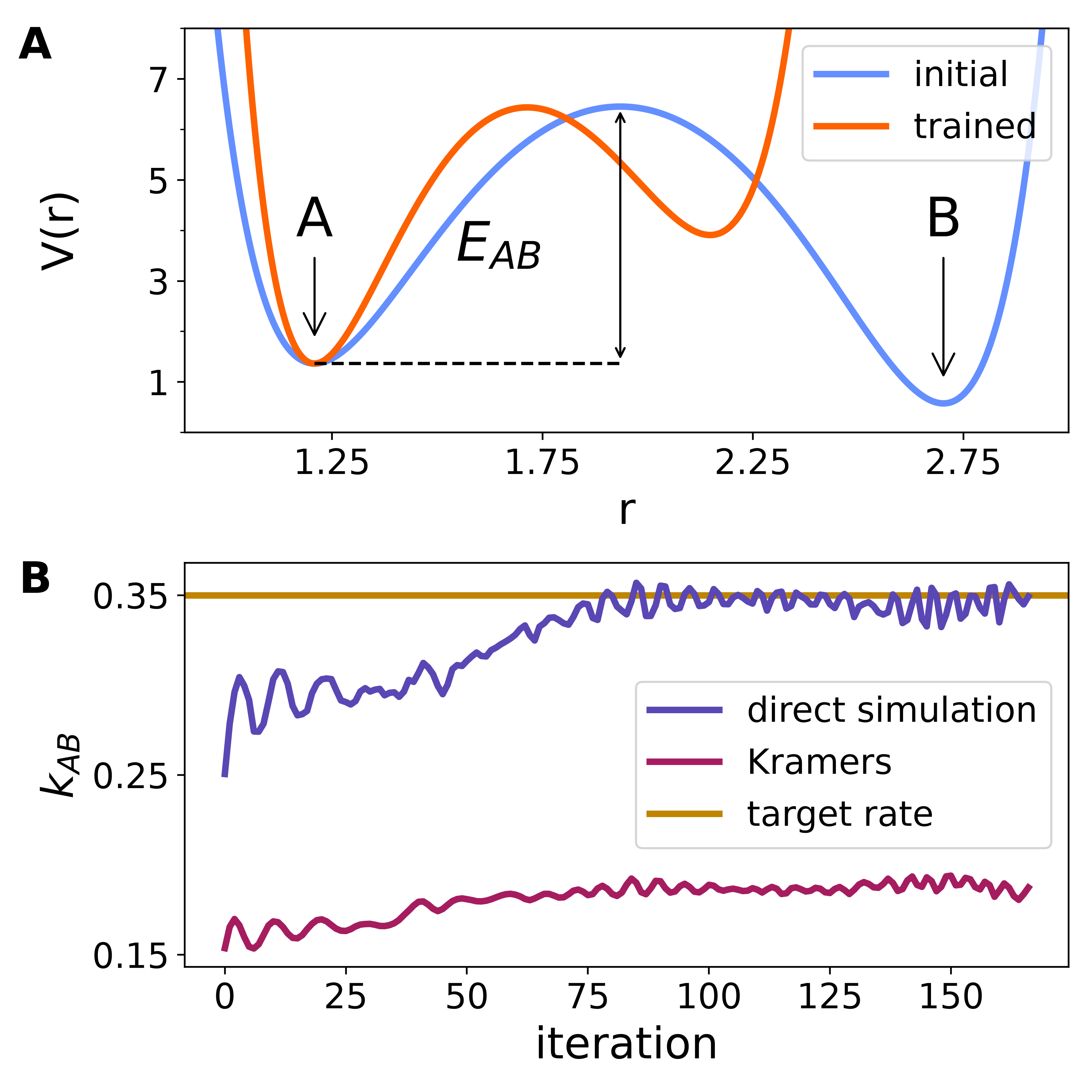}
    \caption{Inverse design of a bistable dimer. (A) Potential energy as a function of the dimer length $r$ before and after training. (B) The transition rate $k_{AB}$ is trained to a target of 0.35 while fixing the total energy barrier.} 
    \label{fig:bistable}
\end{figure}

As a simple illustration, we first consider a bistable
dimer in three dimensions whose interaction is described
by a flexible multi-parameter potential (see SI). We optimize the
transition rate while explicitly constraining the energy
barrier between the two states by minimizing a loss function of the form
$\mathcal{L}(\boldsymbol{\phi}) = (k_{AB}(\boldsymbol{\phi}) - k_{AB}^\mathrm{target})^2 + 0.1(E_{AB}(\boldsymbol{\phi}) - E_{AB}^{\mathrm{initial}})^2$.
Despite eliminating the most obvious route to faster transitions, the
optimizer increases the rate by approximately 40\%, instead reshaping
other features of the landscape that control the
kinetics (Fig.~\ref{fig:bistable}). This simple example
illustrates an important feature of the approach: kinetic
optimization need not rely on identifying a particular
microscopic quantity, such as a barrier height, to tune in
advance.

\begin{figure}[!htbp]
    \centering
    \includegraphics[width=0.9 \linewidth]{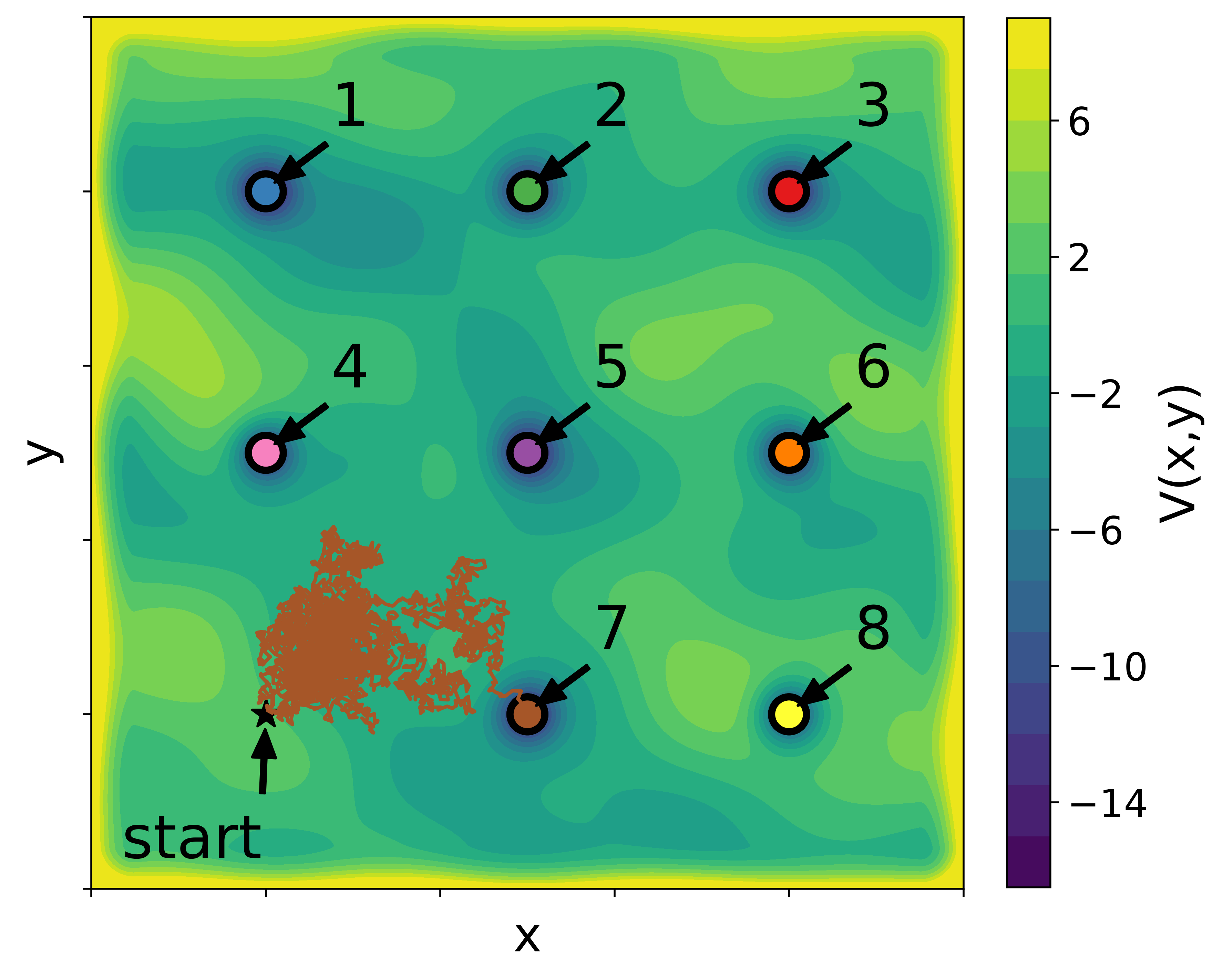}
    \caption{The initial potential energy landscape $V(x,y)$ within which passive particles (brown trajectory), active particles, non-reciprocal dimers and trimers evolve. The landscape is made up of three parts. Harmonic walls along the sides prevent the particles from escaping. Eight deep Gaussian target wells trap the particles (colored circles). And ten two-dimensional sinusoidal waves $V_{\sin}(x,y) = \frac{1}{2} \sum_{i=1}^{10} A_i \sin(f^x_i x + f^y_i y + \Phi_i)$ parametrized by amplitudes $A_i$, frequencies $f^x_i$ and $f^y_i$ and phases $\Phi_i$ (see SI). 
    By changing the parameters $\{A_i, f^x_i, f^y_i, \Phi_i\}$ we can selectively target one or more wells with prescribed probabilities.
    }
    \label{fig:rugged_init}
\end{figure}

\begin{figure*}[!htbp]
    \centering
    \includegraphics[width=1 \textwidth]{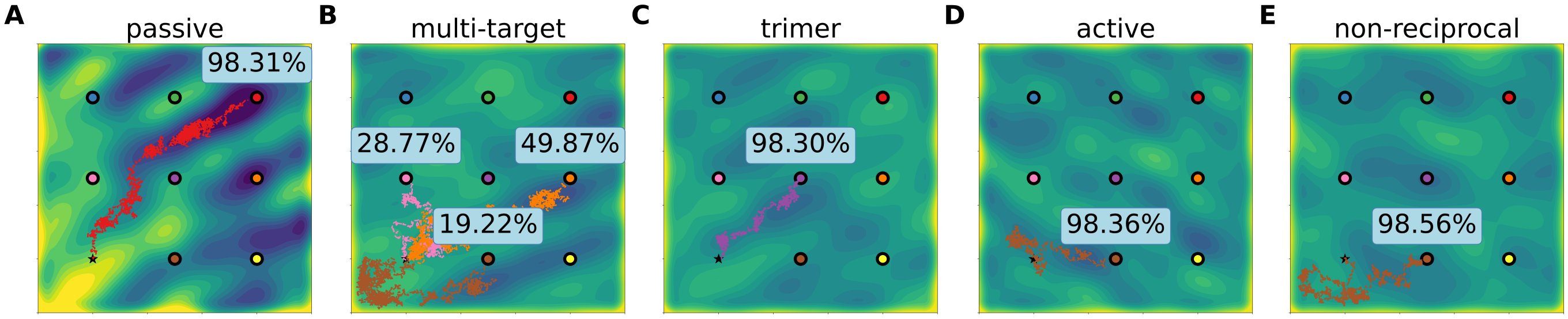}
    \caption{Final energy landscapes for the passive, multi-target, trimer, active, and non-reciprocal systems. We show one or more representative paths for all five cases. The target wells are highlighted with colored circles. The measured probability of reaching a target state is given by the value in the box above it. The target probabilities are 100\% in all cases except for the multi-target case, which have targets of 30\% (pink state), 50\% (orange state), and 20\% (brown state). 
    See Fig.~\ref{fig:rugged-all} in the SI for training details.}
    \label{fig:rugged-all_5}
\end{figure*}

We next turn to the regime for which such flexibility in the shape of the potential becomes essential: kinetic design in a rugged landscape with many competing outcomes and no obvious parameter to tune. We consider a particle initialized at a fixed position in a two-dimensional landscape containing eight deep target wells (Fig.~\ref{fig:rugged_init}). The remaining landscape is generated by a superposition of ten sinusoidal modes whose amplitudes, frequencies, and phases provide 40 independently tunable parameters. Each trajectory terminates upon reaching one of the eight targets, so that the central observables are the probabilities $p_i$ of reaching each state $i$ and the mean first-passage time $\tau$ of reaching any state. Unlike the bistable example above, these probabilities depend collectively on the many minima, barriers, and competing routes encountered across the landscape; there is therefore no single local feature whose modification determines the outcome. 

We first consider a single passive particle and ask whether these stochastic outcomes can be controlled directly. Starting from the same initial landscape, we can optimize the 40 parameters to make any one of the eight target states overwhelmingly likely while constraining the mean first-passage time to remain near its initial value. 
Specifically, we define the loss function $\mathcal{L}(\boldsymbol{\phi}) = \sum_i (p_i(\boldsymbol{\phi}) - p_i^\mathrm{target})^2 + \lambda (\tau(\boldsymbol{\phi)} - \tau^{\mathrm{initial}})^2$.
For example, Fig.~\ref{fig:rugged-all_5}A shows an optimized landscape where the top-right target is reached $98.3\%$ of the time. More generally, the target need not be unique: by specifying several desired probabilities $p_i$ simultaneously, we can train the landscape to partition trajectories among multiple final states on demand (Fig.~\ref{fig:rugged-all_5}B). Thus, rather than simply accelerating motion toward one basin, the optimization can reshape the branching statistics of the full trajectory ensemble, providing direct control over where stochastic trajectories terminate while approximately preserving their overall timescale.

Importantly, nothing in this construction requires the dynamics to arise from a simple pairwise-additive potential. To demonstrate this, we consider three examples.  We first replace the single particle by a trimer with trainable pairwise and three-body interactions and again drive the probability of reaching a chosen target above $98\%$ (Fig.~\ref{fig:rugged-all_5}C). We then consider two nonequilibrium examples: a self-propelled active particle~\cite{romanczuk_active_2012, bechinger_active_2016} and a dimer with nonreciprocal interactions that violate action-reaction symmetry~\cite{ivlev_statistical_2015, fruchart_non-reciprocal_2021, osat_escaping_2024}. In both cases, the same framework optimizes the relevant microscopic parameters and increases the probability of the selected outcome to above $98\%$ (Fig.~\ref{fig:rugged-all_5}D,E). Taken together, these examples demonstrate that differentiable path reweighting can control stochastic outcomes across high-dimensional conservative, three-body, active, and nonreciprocal dynamics without requiring a model-specific derivation of the kinetic gradient. So far, however, all trajectory ensembles have been generated directly; we next ask whether the same approach can be used when the events of interest are too rare for brute-force sampling.

\begin{figure*}[!htbp]
    \centering
    \includegraphics[width=0.95 \textwidth]{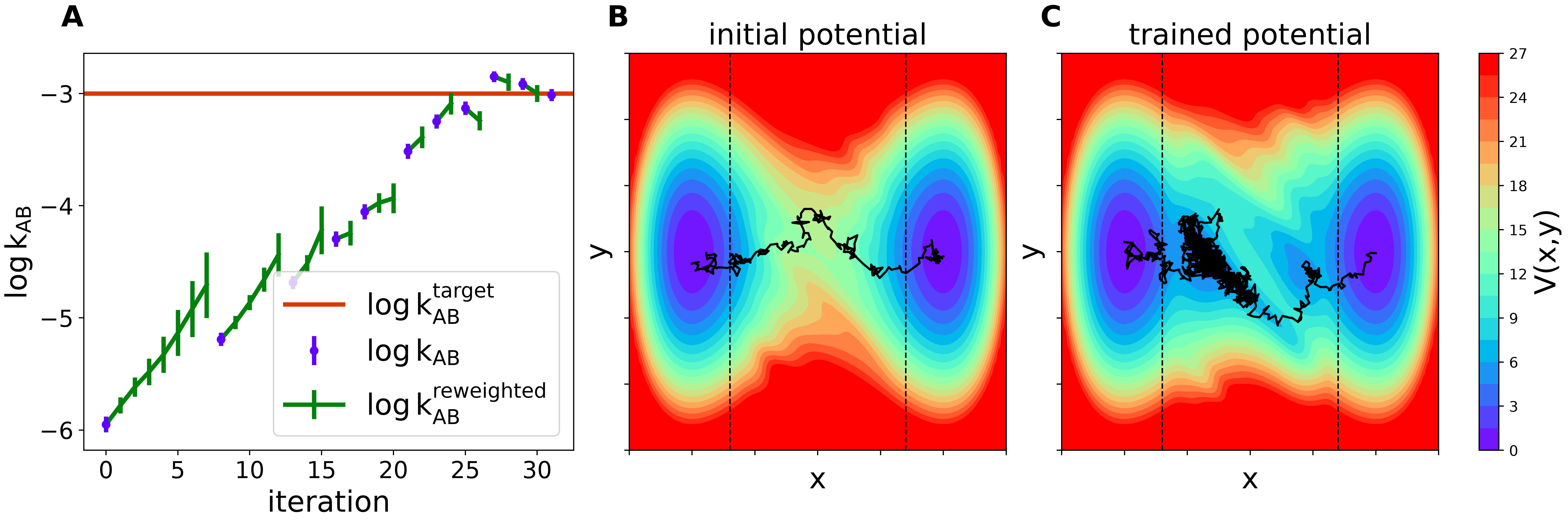}
    \caption{We train a simple two-dimensional potential with the help of transition interface sampling to efficiently overcome the roughly $15 \:k_BT$ energy barrier. (A) This lets us target rates that are multiple orders of magnitude larger than the initial value. We use path reweighting to both extrapolate and optimize the rate. We rerun the TIS calculation if the effective sample size drops too much, which can also be seen in the increasing errors as we extrapolate. As the barrier decreases in height the path length increases which makes path reweighting harder, making it necessary to rebuild the path ensemble more often. The two-dimensional potential with two stable states, (B) before training and (C) after training with representative reactive trajectories in black. We add a trainable neural network potential on top, which we restrict to only act on the transition state region between the two dashed lines with the help of two smoothing functions (see Appendix~\ref{sec:SI-TIS}).}
    \label{fig:TIS}
\end{figure*}

The examples above rely on direct simulation to generate trajectory ensembles, an approach that breaks down when the kinetic process of interest is a rare event. The reason for this is twofold: first, the trajectories themselves become long, making direct evaluation difficult, and second, the Girsanov reweighting becomes numerically unreliable for long trajectories.
We therefore next ask whether differentiable path reweighting can be combined directly with enhanced path-sampling methods. We consider a two-dimensional bistable system whose two metastable states are separated by a large energy barrier and use transition interface sampling (TIS) to efficiently generate the ensemble of reactive trajectories connecting them~\cite{van_erp_novel_2003, van_erp_elaborating_2005, bolhuis_optimizing_2023}. The underlying smooth double-well potential is held fixed, while a trainable three-layer feedforward neural network acts only within the transition region indicated by the dashed lines in Fig.~\ref{fig:TIS}B,C.
Our goal is to optimize the parameters of this potential to increase the transition rate $k_{AB}$ from about $10^{-6}$ to about $10^{-3}$ by minimizing the loss $\mathcal{L}(\boldsymbol{\phi}) = (k_{AB}(\boldsymbol{\phi}) - k_{AB}^{\mathrm{target}})^2$, thereby posing a high-dimensional inverse-design problem in a regime where the relevant trajectories themselves are too rare to obtain efficiently by brute-force simulation.

In the previous examples, we calculate the gradients at the same parameter values for which the trajectories were generated, i.e. $\boldsymbol \phi = \boldsymbol \theta$. This means that all path weights $W$ are strictly equal to $1$, though their gradients are not trivial. However, generating an ensemble of trajectories that represent rare events is comparatively expensive even when relying on TIS. Therefore, we now exploit finite path reweighting, where we reuse trajectories generated at $\boldsymbol \theta$ to calculate the gradient at $\boldsymbol \phi \neq \boldsymbol \theta$~\cite{bolhuis_optimizing_2023}.

After generating an ensemble at parameters $\boldsymbol{\theta}$, we use differentiable path reweighting to calculate the rate and its gradient, take an optimization step, and then reweight the same trajectories to the new parameters rather than immediately resampling. 
Both the rate and its gradient can therefore be reevaluated at parameter values for which
trajectories have not yet  been generated. We continue to reuse the ensemble over successive optimization steps and generate a new TIS ensemble only when the effective sample size (ESS), as defined in Ref.~\cite{carmichael_new_2012}, drops by a factor of 3. The loss of overlap is visible directly in Fig.~\ref{fig:TIS}A: the uncertainty of the reweighted estimate grows as the optimization moves away from the parameter values at which the ensemble was sampled, and falls again when a new ensemble is generated (blue points).

Using this procedure, the transition rate increases by several orders of magnitude and approaches the prescribed target (Fig.~\ref{fig:TIS}A), while the optimized machine-learned interaction develops a structured landscape within the transition region (Fig.~\ref{fig:TIS}B,C). 
The learned potential in (C) is one of many possible solutions, and was found by generating only 11 trajectory ensembles.
Thus, path reweighting serves two complementary roles within the same optimization: locally, its derivative provides the kinetic gradient, while at finite parameter displacements it allows expensive trajectory ensembles to be reused across multiple optimization steps. Together with the preceding examples, this shows that differentiable path reweighting can accommodate complexity both in the microscopic model and in the method used to sample the trajectory ensemble.


In summary, we have developed a general framework for kinetic inverse design by combining path reweighting with automatic differentiation. Rather than differentiating through the stochastic generation of trajectories, we differentiate the statistical weight assigned to each trajectory to obtain gradients of arbitrary trajectory-ensemble observables with respect to the parameters controlling the underlying dynamics. 
Importantly, path observables do not need to be a differentiable function of the trajectory at all, and may be, e.g.,  an indicator of which state was reached or a first-passage time defined by a stopping rule.
These are precisely the quantities for which differentiating through the trajectory generation process returns no useful gradient.

These results make it possible to move beyond kinetic design strategies based on a small number of analytically chosen perturbations or obvious landscape features. Across the examples considered here, the same framework controls transition rates, first-passage outcomes, and branching probabilities in systems ranging from simple barrier-crossing dynamics to rugged, high-dimensional landscapes with three-body, active, nonreciprocal, and machine-learned interactions. Combined with transition interface sampling, it also extends naturally to rare-event regimes in which the relevant trajectory ensembles cannot be generated efficiently by direct simulation. These results establish a general route toward \emph{path-space inverse design}: rather than designing only which configurations are stable, one can directly optimize the statistics of the trajectories by which stochastic systems evolve.

The major practical limitation is statistical overlap between path ensembles. As the model
parameters move farther from those used to generate a trajectory
ensemble, the path weights become increasingly heterogeneous and the
uncertainty of reweighted observables and gradients grows; for
sufficiently large changes, new trajectories must be generated.
Because $\ln W$ is a sum over integration steps and over
degrees of freedom (Eq.~\ref{eq:lnW}), its variance is extensive in both
trajectory length and system size. 
This limitation therefore becomes more severe both for long
trajectories, for which path-weight variance can grow
rapidly~\cite{kieninger_path_2021, wang_marginal_2026}, which is directly visible in Fig.~\ref{fig:TIS}A, as well as for larger systems.
Rare-event methods such as TIS partly mitigate this difficulty by
focusing sampling on  short, dynamically relevant trajectories,
while the finite-reweighting strategy demonstrated here allows each expensive ensemble to be reused over multiple optimization steps.
Variance-reduction schemes such as marginal Girsanov
reweighting~\cite{wang_marginal_2026}
offer a route to larger usable displacements. Because optimizing a single rate is
strongly underdetermined, a natural extension is a maximum-caliber-type
regularization~\cite{presse_principles_2013,brotzakis_method_2021, bolhuis_maximum_2021}
that adds the path-space Kullback--Leibler divergence
$D_\mathrm{KL}(\mathcal{P}_{\boldsymbol\phi}\,\|\,\mathcal{P}_{\boldsymbol\theta})$ to the loss which selects, among all parameters that
meet the kinetic target, those whose dynamics deviate least from the reference model, and
is available from the same path weights at no extra cost. It penalizes changes to the forces where the system spends most of its time, such as the stable states, while leaving the rates free to change.
While a direct application of path reweighting to perturbations in the diffusion tensor is not possible, recent work has shown~\cite{klinger_computing_2025} that accurate gradients with respect to the diffusion tensor can still be derived.

Finally, because the drift in Eq.~\ref{eq:SDE-1} may depend explicitly on time,
the same construction applies to time-dependent protocols
$\bm{\theta}(t)$, extending the approach from designing interactions to
designing the schedules that drive a system between states~\cite{engel_optimal_2023, davis_optimal_2026}.
Natural next steps include training coarse-grained and machine-learned
models against measured rates and relaxation times and extending the
construction to underdamped dynamics~\cite{kieninger_girsanov_2023}.
More broadly, the framework separates the problem of \emph{sampling} relevant trajectories from the problem of \emph{differentiating} their statistics. This modularity should make it possible to combine differentiable path reweighting with increasingly sophisticated trajectory-sampling methods and highly parameterized interaction models, opening new opportunities to design dynamical function in complex nanoscale systems where no simple kinetic control variable is known.

\section*{Appendix}
\label{sec:SI}

\subsection{Langevin Dynamics simulations}

We run overdamped Langevin dynamics, i.e. Brownian dynamics, simulations with a force $F(x_k; \boldsymbol{\theta})$ that depends on the current state of the system $x_k$ and a set of tunable parameters $\boldsymbol{\theta}$
\begin{equation}
    x_{k+1} - x_k = \frac{\Delta t}{\gamma}F(x_k;\boldsymbol \theta) + \left( \frac{2 k_B T \Delta t}{\gamma}\right)^{1/2} \xi_k,
\end{equation}
with white noise $\xi_k$, a friction coefficient $\gamma = 1$ and thermal energy $k_{\mathrm{B}}T=1$ using a time step of $\Delta t = 10^{-3}$. The force $F(x_k; \boldsymbol{\theta})$ depends on parameters $\boldsymbol{\theta}$ which we optimize via path reweighting derived gradients.

\subsection{Path probabilities}
For a system undergoing Brownian motion using the Euler-Maruyama integration scheme, the single step probability density is given by
\begin{gather}
    p(x_{k+1} | x_k; \boldsymbol{\theta}) = \left(\frac{\gamma}{4\pi k_{\mathrm{B}} T \Delta t}\right)^{d/2} \times\\ 
    \times \exp{\left[-\frac{\gamma}{4 k_{\mathrm{B}} T \Delta t} \lVert x_{k+1} - x_k + \frac{\Delta t}{\gamma} F(x_k;  \boldsymbol{\theta})\rVert^2  \right]}. \nonumber
\end{gather}

From this we can compute the probability of generating a path $X = [x_0, x_1,...,x_{N}]$ as
\begin{equation}
    \mathcal{P}[X; \boldsymbol{\theta}] = \prod_{k=0}^{N-1} p(x_{k+1} | x_k; \boldsymbol{\theta}).
\end{equation}

\subsection{Path reweighting}
For generic stochastic differential equations of the form

\begin{equation}
    \mathrm{d}x_t = F(x_t,t;\boldsymbol{\theta})\mathrm{d}t + \Sigma(x_t,t) \mathrm{d}\xi_t
    \label{eq:SDE_generic}
\end{equation}
we can write the discretized logarithm of the path reweighting factor $\ln W(X; \boldsymbol\phi, \boldsymbol\theta)$ for a single trajectory $X$ generated using the force field $F(x_k, k; \boldsymbol{\theta})$ in the following way

\begin{gather}
    \delta(x_k,k) =\Sigma(x_k, k)^{-1} (F(x_k, k; \boldsymbol\phi) - F(x_k, k; \boldsymbol\theta))\\
    \ln W(X; \boldsymbol\phi, \boldsymbol\theta) = \sum_{k=0}^{N-1} \delta(x_k, k)^\intercal \xi_k - \frac{1}{2}\sum_{k=0}^{N-1}\lVert\delta(x_k, k)\rVert^2 \Delta t,
    \label{eq:lnW}
\end{gather}
where $I$ is a $d \times d$ dimensional identity matrix, $\Sigma(x_k, k)$ is a $d \times d$ dimensional matrix and $\delta(x_k, k)$ as well as $F(x_k,k;\theta)$ are $d$ dimensional vectors.

We can then compute the derivative of the path reweighting factor W with respect to the parameters using the $\mathrm{jax.grad}$~\cite{jax2018github} function and from this compute gradients of path ensemble averages.

\subsection{Score function estimator derivation}
\label{sec:SI-score}
To derive the score-function estimator we make use of the fact that $W(X;\boldsymbol{\phi},\boldsymbol{\theta}) = \frac{\mathcal{P}[X;\boldsymbol{\phi}]}
{\mathcal{P}[X;\boldsymbol{\theta}]}$. Expanding the gradient of a path observable (Eq.~\ref{eq:reweighting_grad}) gives

\begin{equation}
    \nabla_{\boldsymbol{\phi}}
\langle O\rangle_{\boldsymbol{\phi}}
=
\frac{
(\sum_i O_i \nabla_{\boldsymbol{\phi}} W_i )(\sum_i W_i) - (\sum_i O_i W_i )(\sum_i \nabla_{\boldsymbol{\phi}} W_i)
}{
(\sum_i W_i)^2
},
\end{equation}
where $W_i = W(X_i;\boldsymbol{\phi},\boldsymbol{\theta})$ and $O_i = O[X_i]$. Setting $\boldsymbol{\phi} = \boldsymbol{\theta}$ leads to $W_i = 1$ and $\sum_i W_i = N$ and the expression simplifies to

\begin{align}
    \nabla_{\boldsymbol{\phi}}
\langle O\rangle_{\boldsymbol{\phi}}
&=
\frac{1}{N} \sum_i O_i \nabla_{\boldsymbol{\phi}} W_i|_{\boldsymbol{\phi} = \boldsymbol{\theta}}\\
&- \left( \frac{1}{N}\sum_i O_i\right) \left( \frac{1}{N}\sum_i \nabla_{\boldsymbol{\phi}} W_i|_{\boldsymbol{\phi} = \boldsymbol{\theta}}  \right).
\end{align}
Using the fact that $\nabla_{\boldsymbol{\phi}} \mathcal{P}[X;\boldsymbol{\phi}] = \mathcal{P}[X;\boldsymbol{\phi}] \nabla_{\boldsymbol{\phi}} \ln \mathcal{P}[X;\boldsymbol{\phi}]$
we have
\begin{align}
 \nabla_{\boldsymbol{\phi}} W(X_i;\boldsymbol{\phi},\boldsymbol{\theta})|_{\boldsymbol{\phi} = \boldsymbol{\theta}} &= \frac{\nabla_{\boldsymbol{\phi}} \mathcal{P}[X_i;\boldsymbol{\phi}]|_{\boldsymbol{\phi} = \boldsymbol{\theta}}}{\mathcal{P}[X_i;\boldsymbol{\theta}]} \nonumber\\
 &= \nabla_{\boldsymbol{\phi}} \ln \mathcal{P}[X_i;\boldsymbol{\phi}]|_{\boldsymbol{\phi} = \boldsymbol{\theta}}.
\end{align}
Taking the number of samples $N \to \infty$ we end up with
\begin{align}
     \nabla_{\boldsymbol{\theta}}
\langle O\rangle_{\boldsymbol{\theta}} &= \langle O\, \nabla_{\boldsymbol{\theta}} \ln \mathcal{P}[X;\boldsymbol{\theta}]\rangle_{\boldsymbol{\theta}} - \langle O\rangle_{\boldsymbol{\theta}} \langle \nabla_{\boldsymbol{\theta}} \ln \mathcal{P}[X;\boldsymbol{\theta}]\rangle_{\boldsymbol{\theta}} \\
&= \langle O\, \nabla_{\boldsymbol{\theta}} \ln \mathcal{P}[X;\boldsymbol{\theta}]\rangle_{\boldsymbol{\theta}}
\end{align}
since $\langle \nabla_{\boldsymbol{\theta}} \ln \mathcal{P}[X;\boldsymbol{\theta}]\rangle_{\boldsymbol{\theta}} = 0$. This is the standard score-function estimator~\cite{williams_simple_1992, warren_malliavin_2012}.

\subsection{Transition interface sampling}
\label{sec:SI-TIS}

We model the potential energy surface by a differentiable combination of two terms. A bistable base potential $V_0(x,y)$ and a perturbation $V_{\mathrm{NN}}(x,y)$ that only acts on the transition state region between $-0.65 \leq x \leq 0.65$, which we achieve with the help of two $C^1$ smoothing functions $S_0(x), S_1(x)$ that interpolate between $0$ and $1$. The perturbation is given by a small feedforward neural network with $151$ tunable parameters. In this way the perturbation only acts on the transition state region, leaving the stable states unchanged.

\begin{gather}
    V_0(x,y) = 15 ((x^2 - 1)^2 + y^2) \nonumber \\
    V_\mathrm{NN}(\mathbf{r}) = M_3\,\mathrm{swish}\!\Big(M_2\sin\!\big(10\
    (M_1 z+b_1)\big)+b_2\Big)+b_3 \nonumber \\
    V(x, y) = V_0(x,y) + 100 S_0(x) S_1(x) V_{\mathrm{NN}}(x,y)
\end{gather}

where $z=(x,y)^\intercal$ and $\mathrm{swish}(z) = z/(1+e^{-z})$~\cite{ramachandran_searching_2017}. The swish and the sine function act elementwise. $M_k$ is a trainable matrix of dimension $M_1 = 10 \times 2, M_2 = 10 \times 10$ and $M_3 = 1 \times 10 $ and $b_k$ is a trainable vector of dimension $b_1 = 10, b_2 = 10$ and $b_3 = 1$.

\begin{gather}
S_0(x)=\begin{cases}0, & x<x_{c_0}\\ f(x,x_{c_0},x_{o_0}), & x_{c_0}\le x<x_{o_0}\\ 1, & x\ge x_{o_0}\end{cases}\nonumber\\
S_1(x)=\begin{cases}1, & x\le x_{o_1}\\ f(x,x_{c_1},x_{o_1}), & x_{o_1}<x<x_{c_1}\\ 0, & x\ge x_{c_1}\end{cases}\nonumber
\end{gather}
\begin{gather}
f(x, x_c, x_o) = (x_c^2 - x^2)^2 (x_c^2 + 2 x^2 - 3 x_o^2) / (x_c^2 - x_o^2)^3 \nonumber
\end{gather}
with $x_{c_0} = -0.65, x_{o_0} = -0.25, x_{c_1} = 0.65, x_{o_1} = 0.25$.

We train the system by minimizing the following loss function
\begin{equation}
\mathcal{L}(\boldsymbol{\theta}) = \left( k_{AB}(\boldsymbol{\theta}) - k_{AB}^{\mathrm{target}} \right)^2
\end{equation}
where $\boldsymbol{\theta}=\{M_k, b_k\}$. $A$ is the stable state on the left and $B$ is the stable state on the right, where the stable states are defined as $A = \{x<-1\}$ and $B = \{x>1\}$ respectively and the TIS interfaces $\lambda_i$ were along the $x$-axis at $-0.7, -0.6, -0.5, -0.4, -0.3, -0.2, -0.1 $. We shoot $10000$ trajectories per interface and a shot is terminated when the stable states have been reached. Furthermore we use a Gaussian selection scheme for sampling the shooting point from the last trajectory. 
The rate is evaluated with the TIS expression~\cite{van_erp_novel_2003,van_erp_elaborating_2005}
$k_{AB} = \Phi_{A,0}\prod_{i=0}^{n-1}\tilde{P}_A(\lambda_{i+1}|\lambda_i)$, where $\tilde{P}_A(\lambda_{i+1}|\lambda_i)$ are the reweighted crossing probabilities $\tilde{P}_A(\lambda_{i+1}|\lambda_i) = \sum_{j\in[i^+]} \tilde{W}_j\,
  H\!\left(\lambda^{\max}[X_j]-\lambda_{i+1}\right) $,
$\Phi_{A,0}$ is the flux of trajectories leaving $A$ through the first interface
$\lambda_0$, the sum runs over the paths $X_j$ of the ensemble of interface $\lambda_i$
with weights $\tilde{W}_j$ normalized within that ensemble [Eq.~(4)],
$\lambda^{\max}[X_j]$ is the largest value of the order parameter $\lambda = x$ along
$X_j$, $H$ is the Heaviside step function, and $\lambda_n = 1$ is the boundary of $B$.
Because $V_\mathrm{NN}$ vanishes for $x < -0.65$, the flux does not depend on the
trained parameters and only the crossing probabilities need to be reweighted.
We compute a new path ensemble if the effective sample size $N_{\mathrm{ess}} = \exp(-\sum_i \tilde{W}_i \ln \tilde{W}_i)$ drops by more than a factor of 3.

\bibliography{bibliography.bib}

\clearpage 

\section*{Supplemental Information}
\subsection*{Model details}

\subsubsection{Bistable dimer}\label{sec:bistable_dimer}

We model the bistable dimer as a differentiable combination of two Morse potentials

\begin{gather}
    V(r) = \epsilon_0 \left( e^{-2 \alpha_0 (r-r_0)} - 2 e^{-\alpha_0 (r-r_0)}\right) + cr \nonumber  \\ 
    + \epsilon_1\left( e^{-2 \alpha_1 (r_1-r)} - 2 e^{-\alpha_1 (r_1-r)}\right), 
\end{gather}
where $r$ is the length of the dimer and the seven-dimensional parameter vector $\theta = \{\epsilon_0, \alpha_0, r_0, \epsilon_1, \alpha_1, r_1, c\}$ is optimized to control the rate $k_{AB}$ from the closed state $A$ to the open state $B$ while keeping the height of the energy barrier $E_{AB}$ separating $A$ from $B$ close to its initial value.

We train the model by minimizing the following loss function
\begin{equation}
\mathcal{L}(\boldsymbol{\theta}) = (k_{AB}(\boldsymbol{\theta}) - k_{AB}^{\mathrm{target}})^2 + \lambda (E_{AB}(\boldsymbol{\theta}) - E_{AB}^{\mathrm{initial}})^2,
\end{equation}
where $E_{AB}^{\mathrm{initial}}$ is the initial height of the energy barrier separating $A$ from $B$ and $\lambda = 0.1$ is a penalty weight that controls the relative importance of the two loss terms. We compute the rate $k_{AB}$ from the mean first passage time $\tau_{AB}$ $k_{AB} = 1/\tau_{AB}$, $\tau_{AB}$ is the average length of $1000$ trajectories that were initialized such that $r = A$ and that were terminated when $r >= B$.

\begin{figure*}[!htbp]
    \centering
    \includegraphics[width=1 \textwidth]{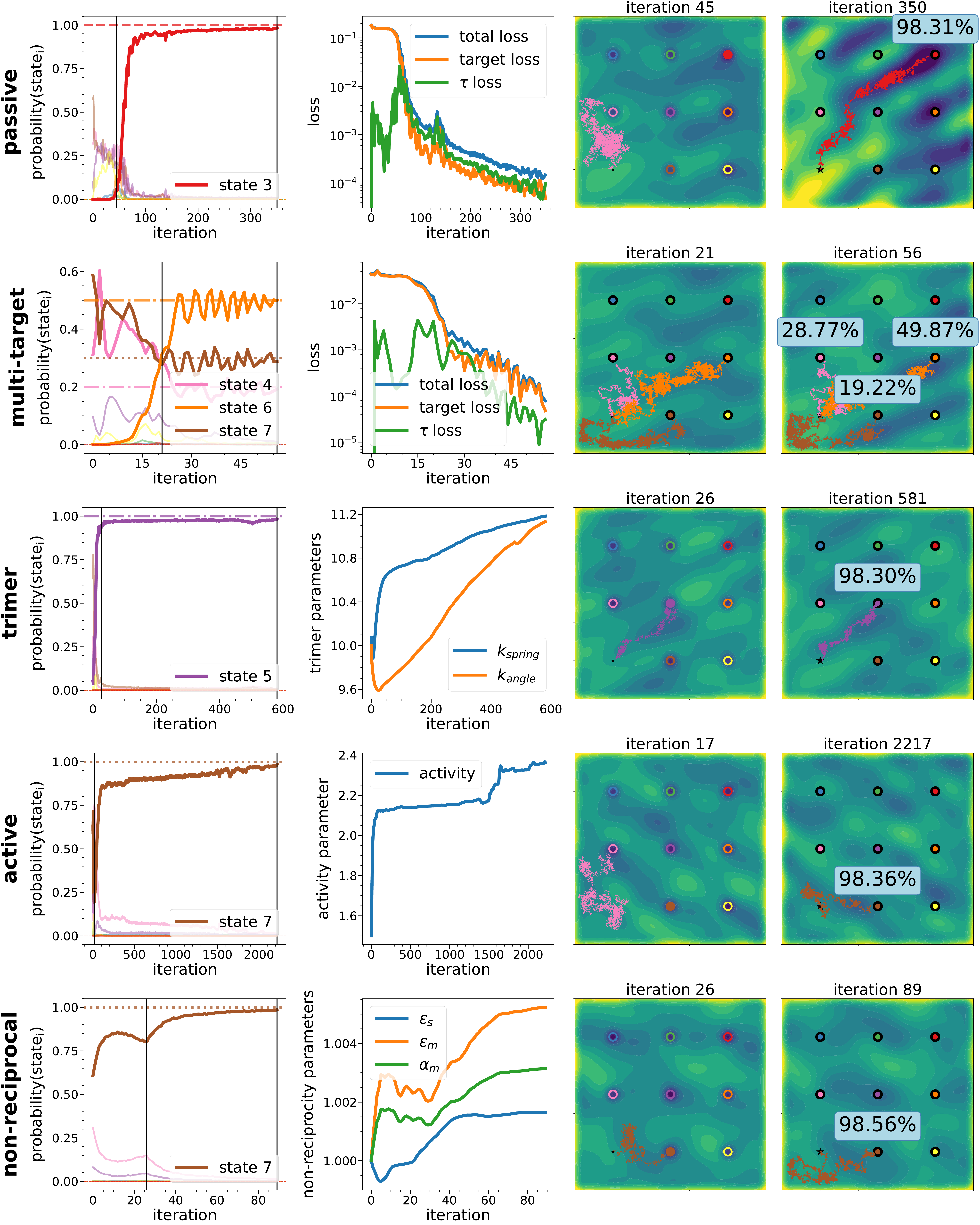}
    \caption{Training data for the passive, multi-target, trimer, active, and non-reciprocal systems. We plot the probability of reaching a certain state in the leftmost column, and either the loss or model parameters that are not part of the sinusoidal landscape in the column next to it. For each model we also plot the final trained potential in the rightmost column and an intermediate potential to the left of it, both of which are marked by a black vertical line in the leftmost plot.}
    \label{fig:rugged-all}
\end{figure*}

\subsubsection{2D rugged landscape}
\label{sec:SI-rugged}

We model the two-dimensional rugged landscape, parametrized by the vector $\mathbf{r} = [x, y]^\intercal$, as a differentiable combination of three potentials. A wall potential $V_{\textrm{wall}}$, Gaussian wells $V_{\textrm{gauss}}$ and a tunable sinusoidal potential $V_{\sin}$

\begin{align}
    V(\mathbf{r}) = V(x, y) =& \; V_{\sin}(x,y) + V_{\textrm{wall}}(x) + V_{\textrm{wall}}(y) \nonumber\\
    & - \sum_{i} V_{\textrm{gauss}}(x, \mu_{i_{x}}) V_{\textrm{gauss}}(y, \mu_{i_{y}})
\end{align}

\begin{gather*}
 V_{\sin}(x,y) = \frac{1}{2} \sum_{i} A_i \sin(f_i^x x + f_i^y y+ \Phi_i)
 \label{eq:V_sin} \nonumber\\
 V_{\mathrm{gauss}}(x, \mu) = \frac{1}{\sigma\sqrt{2 \pi}} \exp^{-\frac{(x - \mu)^2}{2 \sigma^2}} \nonumber\\
 \begin{align}
    V_{\textrm{wall}}(x) =& 
    \begin{cases}
      100 (x - w_{\min})^2, & \mathrm{if} \quad x < w_{\min}, \nonumber \\
      0, & \mathrm{if} \quad w_{\min} \leq x \leq w_{\max}, \nonumber \\
      100 (x - w_{\max})^2, & \mathrm{if} \quad x > w_{\max}, \nonumber \\
    \end{cases}
 \end{align}
\end{gather*}
with $\mathbf{\mu} = [[2,5], [2,8], [5,2], [5,5], [5,8], [8,2], [8,5], [8,8]]$, $\sigma=0.25$, $w_{\min}=0.5$, $w_{\max}=9.5$, and there are each $10$ $A_i$, $f_i^x$, $f_i^y$, $\Phi_i$ and all initial values are drawn from a uniform distribution between $-3$ and $3$.

To optimize the landscape we minimize the following loss function
\begin{equation}
    \mathcal{L}(\boldsymbol{\theta}) = \sum_i (p_i(\boldsymbol{\theta}) - p_i^{\mathrm{target}})^2 + \lambda (\tau(\boldsymbol{\theta}) - \tau^{\mathrm{initial}})^2
    \label{eq:loss_rugged}
\end{equation}
where $\lambda$ was chosen between $0.001 < \lambda < 0.1$, depending on the individual training runs. $\theta = \{A_i, f_i^x, f_i^y, \Phi_i\}$ is the set of trainable parameters of the sinusoidal potential $V_{\sin}$, $p_i$ are the occupation probabilities of the target wells and $p_i^{\mathrm{target}}$ are the corresponding targets, $\tau$ is the mean first passage time, with $\tau^{\mathrm{initial}}$ the mean first passage time of the initial potential. To compute $p_i$ and $\tau$ we run $10000$ independent simulations that are completed when one of the target wells has been reached.

\subsubsection{Trimer}
We use three particles $\mathbf{r}_0$, $\mathbf{r}_1$, $\mathbf{r}_2$ and $\mathbf{r} = [\mathbf{r}_0,\mathbf{r}_1,\mathbf{r}_2]^\intercal$. Particles $\mathbf{r}_0$ and $\mathbf{r}_1$ as well as particles $\mathbf{r}_1$ and $\mathbf{r}_2$ are connected by harmonic springs with tunable spring constant $k_{\mathrm{spring}}$. We further add the harmonic angle bending interaction $V_{\mathrm{angle}}$ with tunable angle bending constant $k_{\mathrm{angle}}$ that depends on the angle $\varphi_{012}$ between $\mathbf{r}_0,\mathbf{r}_1$ and $\mathbf{r}_2$. The total energy $U$ is then given by the sum of the spring and angle bending interactions together with the rugged potential $V$ 

\begin{gather}
    U(\mathbf{r}) = V_{\mathrm{spring}}(d_{01}(\mathbf{r}),d_{12}(\mathbf{r})) + V_{\mathrm{angle}}(h(\mathbf{r}))\nonumber\\
    + V(\mathbf{r}_0) + V(\mathbf{r}_1) + V(\mathbf{r}_2)\\
    V_{\mathrm{spring}}(d_{01}, d_{12}) = \frac{1}{2} k_{\mathrm{spring}} ((d_{01}- d_0)^2 + (d_{12}- d_0)^2) \nonumber \\
    V_{\mathrm{angle}}(\varphi_{012}) = \frac{1}{2} k_{\mathrm{angle}} \varphi_{012}^2 \nonumber
\end{gather}
where $d_0 = 0.1$ and $d_{ij}$ are the distances between particles $i$ and $j$ which we compute as $d_{01} = \lVert \mathbf{r}_1 - \mathbf{r}_0 \rVert$ and $d_{12} = \lVert \mathbf{r}_2 - \mathbf{r}_1 \rVert$. The angle $\varphi_{012}$ is computed via the function $\varphi_{012} = h(\mathbf{r}) = \arccos \left[(\mathbf{r}_1 - \mathbf{r}_0)^\intercal (\mathbf{r}_2 - \mathbf{r}_1 )/ \lVert \mathbf{r}_1 - \mathbf{r}_0\rVert \lVert \mathbf{r}_2 - \mathbf{r}_1\rVert \right]$. We train the system by minimizing the loss function Eq.~\ref{eq:loss_rugged} where we have further added $k_{\mathrm{spring}}$ and $k_{\mathrm{angle}}$ to the trainable parameters $\theta = \{A_i, f_i^x, f_i^y, \Phi_i, k_{\mathrm{spring}}, k_{\mathrm{angle}}\}$.

\subsubsection{Active Brownian particle}
We use a single active Brownian particle (ABP) that evolves in the rugged potential $V(\mathbf{r})$ 
\begin{align}
    \dot{\mathbf{r}} &= v_0 \hat{\mathbf{n}}- \frac{1}{\gamma} \nabla V(\mathbf{r})  + \sqrt{2 D_t} \xi_{\mathrm{trans}}\\
    \dot{\vartheta} &= \sqrt{2D_r} \xi_{\mathrm{rot}} \nonumber \\
    \hat{\mathbf{n}} &= (\cos(\vartheta), \sin(\vartheta))  \nonumber
\end{align}
where $v_0$ is the trainable magnitude of the self-propulsion velocity and $\hat{\mathbf{n}}$ is the orientation vector that points in the direction of movement, which is parametrized by the polar angle $\vartheta$. $\xi_{\mathrm{trans}}$ and $\xi_{\mathrm{rot}}$ are the translational and rotational white noise respectively and $D_t$ and $D_r$ are the corresponding diffusion coefficients. We chose $D_t = D_r = 1$ for the experiments and the initial angle $\vartheta_{init}$ is independently drawn from the interval $(0, 2 \pi]$ for each trajectory. We train the system by minimizing the loss function  Eq.~\ref{eq:loss_rugged} where we have further added $v_0$ to the trainable parameters $\theta = \{A_i, f_i^x, f_i^y, \Phi_i, v_0\}$.

\subsubsection{Non-reciprocal forces}
We use a pair of particles with positions $\mathbf{r_0}$, $\mathbf{r_1}$ respectively and $\mathbf{r} = [\mathbf{r_0},\mathbf{r_1}]^\intercal$. They are connected by a harmonic spring with spring constant $\epsilon_{\mathrm{s}}$ and a non-reciprocal Morse interaction that depends on the binding energy $\epsilon_{\mathrm{m}}$ and the range of the interaction $\alpha_{\mathrm{m}}$. Both interaction terms are a function of the distance $d = g(\mathbf{r}) = \lVert \mathbf{r_1} - \mathbf{r_0} \rVert$ between the two particles. The two particles are placed on the rugged potential $V(\mathbf{r)}$ as before. The total force $F(\mathbf{r})$ acting on the particles reads

\begin{gather}
    V_{\mathrm{spring}}(d) = \frac{1}{2} \epsilon_{\mathrm{s}} (d - d_0)^2 \nonumber \\
    V_{\mathrm{morse}}(d) = \epsilon_{\mathrm{m}} (1-\exp(-\alpha_{\mathrm{m}} d))^2 - \epsilon_{\mathrm{m}} \nonumber
\end{gather}
\begin{align}
    F(\mathbf{r}) = \; &- \nabla [V(\mathbf{r_0}) + V(\mathbf{r_1})] -\nabla V_{\mathrm{spring}}(g(\mathbf{r}))\\ 
    \; &- [-1, -1, 1, 1]^\intercal
    \odot \nabla V_{\mathrm{morse}}(g(\mathbf{r})) \nonumber.
\end{align}
Elementwise multiplication of $\nabla V_{\mathrm{morse}}(g(\mathbf{r}))$ by the vector $[-1, -1, 1, 1]^\intercal$ ensures that the second particle chases the first while the first is repelled by the second. We train the system by minimizing the loss function Eq.~\ref{eq:loss_rugged} where we have further added $\epsilon_{\mathrm{s}}$, $\epsilon_{\mathrm{m}}$ and $\alpha_{\mathrm{m}}$ to the trainable parameters $\theta = \{A_i, f_i^x, f_i^y, \Phi_i, \epsilon_{\mathrm{s}}, \epsilon_{\mathrm{m}}, \alpha_{\mathrm{m}}\}$. We terminate the simulation after one of the particles has fallen into one of the Gaussian wells.

\end{document}